\documentclass{article}

\usepackage[dblblindworkshop, final]{neurips_2026}

\usepackage[utf8]{inputenc} 
\usepackage[T1]{fontenc}    
\usepackage{hyperref}       
\usepackage{url}            
\usepackage{booktabs}       
\usepackage{amsfonts}       
\usepackage{nicefrac}       
\usepackage{microtype}      
\usepackage{xspace}
\usepackage{amsmath}
\usepackage{graphicx}
\usepackage{subcaption}
\usepackage{amsfonts}
\usepackage{placeins}
\usepackage[table]{xcolor}
\definecolor{relbench}{HTML}{000000} 
\definecolor{plurel}{HTML}{762A83}   
\definecolor{ours}{HTML}{1B7837}     

\newcommand{\model}{\textsc{SRP}\xspace}

\title{Synthetic Relational Priors (SRP) for Enhancing Relational Foundation Model Pretraining}

\workshoptitle{Geometric Distributional Deep Learning}

\author{%
\normalfont
\begin{tabular}{c@{\hspace{2em}}c}
  \textbf{Xuanming Hu}\thanks{Equal contribution.} &
  \textbf{Kyaw Hpone Myint}\footnotemark[1]\kern0.5em\thanks{Corresponding author.} \\
  Arizona State University & Capital One \\
  \texttt{solomonhxm@gmail.com} & \texttt{kyaw.hponemyint@capitalone.com} \\[1.3ex]
  \textbf{Pragya Srivastava} & \textbf{Alexandre G.R.~Day} \\
  Capital One & Capital One \\
  \texttt{pragya.srivastava@capitalone.com} & \texttt{alexandre.day@capitalone.com} \\[1.3ex]
  \textbf{Pranab Mohanty} & \textbf{Giri Iyengar} \\
  Capital One & Capital One \\
  \texttt{pranab.mohanty@capitalone.com} & \texttt{giridharan.iyengar@capitalone.com} \\
\end{tabular}
}

\begin{document}

\maketitle
\begin{abstract}
Privacy restrictions make large-scale access to real-world relational databases difficult, creating a critical data bottleneck for pretraining Relational Foundation Models (RFMs).
While synthetic generators like PLUREL offer a workaround by creating databases from scratch, their simplified treatment of foreign-key connectivity, temporal dynamics, and missing values fails to capture the complex structural and distributional patterns of real datasets.
To address this, we propose Synthetic Relational Priors (\model), a novel framework for synthesizing relational databases that jointly models graph geometry and data distributions.
\model captures heterogeneous foreign-key connectivity using degree-corrected popularity parameters, models irregular temporal dynamics through continuous event-time sampling, and generates informative missingness using mixed mechanisms.
Our results confirm that \model successfully replicates real-world heavy-tailed topological structures, bursty temporal patterns, and diverse missingness behaviors.
Quantitatively, \model reduces an adversarial discriminator's detection AUROC by 4\% compared to the baseline, indicating that the synthesized relational structures and temporal patterns are significantly harder to differentiate from real-world data.
Finally, when used to pretrain Relational Transformers, \model consistently improves downstream zero-shot classification and regression performance, demonstrating its superior utility for scalable representation learning.
\end{abstract}
\section{Introduction}

Relational databases serve as the foundational infrastructure for a vast array of real-world applications, spanning e-commerce, finance, healthcare, and enterprise analytics~\cite{setyawati2020relational, harrington2016relational, kovalerchuk2000data}.
By distributing information across interconnected tables linked via primary and foreign keys, these systems capture complex relational structures.
Relational Foundation Models (RFMs) seek to harness this structure by learning transferable representations, enabling a single pretrained model to execute a wide variety of downstream predictive tasks.
However, RFMs require massive, diverse datasets to achieve generalizability~\cite{dwivedi2025relational, ranjan2026relational, fey2025kumorfm}.
Acquiring this data poses a major challenge: real-world relational databases are fundamentally scarce in the public domain due to strict privacy constraints regarding sensitive user and proprietary business data~\cite{dove2015privacy,hoofnagle2019european}.
Ultimately, this pervasive data scarcity poses a critical bottleneck that hinders the large-scale pretraining of RFMs.

Synthetic data generation emerges as a promising strategy to overcome this data scarcity~\cite{patki2016synthetic,gueye2023row,hollmann2025accurate}.
However, current synthetic tabular models generally generate isolated tables, failing to capture the essential primary--foreign key linkages that characterize relational architectures~\cite{hollmann2022tabpfn,hollmann2025accurate}.
Conversely, while existing relational data generators do preserve cross-table structures, they typically rely on a real reference database and strictly adhere to its original schema.
This reliance heavily restricts their capacity to synthesize entirely novel databases from scratch~\cite{patki2016synthetic,gueye2023row,pang2024clavaddpm,hudovernik2024relational}.
Consequently, developing a truly scalable relational generator necessitates a holistic approach that jointly models schema topologies, row-level connectivity, and cross-table feature dependencies.

Addressing the need for such comprehensive modeling, PLUREL~\cite{kothapalli2026plurel} introduces a three-stage framework for generating relational databases entirely from scratch.
It first samples a multi-table schema, then generates row-level foreign-key connectivity, and finally populates table features using per-table Structural Causal Models.
While this design successfully enables scalable synthetic pretraining without relying on a real reference database, several aspects of its generation process remain overly simplified.
First, its foreign-key mechanism primarily models block-level compatibility and does not explicitly capture differences in row popularity, even though real databases often contain a small number of highly referenced entities.
Second, its temporal features are driven by evenly spaced row positions.
As a result, neighboring rows are always assigned the same temporal gap, preventing the generator from capturing realistic temporal dynamics such as long inactive periods and sudden bursts of activity~\cite{barabasi2005origin}.
Third, missing values are injected independently at random, even though missingness in real databases is often structured and informative~\cite{rubin1976inference}.

In this paper, we introduce Synthetic Relational Priors (SRP), a novel framework for synthesizing relational databases.
SRP addresses the limitations of previous state-of-the-art synthetic generator (PLUREL ~\cite{kothapalli2026plurel}) by introducing expressive topological, temporal, and missingness mechanisms that better reflect real-world data processes.
By preserving structural diversity and realism, SRP provides highly effective data for large-scale Relational Foundation Model (RFM) pretraining that consistently improves downstream zero-shot classification and regression performance.
Specifically, our main contributions are:

\begin{itemize}
    \item \textbf{Degree-Corrected Foreign-Key Connectivity:} We augment hierarchical block-based connectivity with degree-corrected popularity parameters~\cite{karrer2011stochastic,ball2011efficient}.
    This allows rows within the same structural group to exhibit vastly different reference frequencies, capturing the scale-free degree distributions and structural ``super-nodes'' found in real enterprise databases.
    
    \item \textbf{Irregular Continuous-Time Dynamics:} We separate discrete row indices from continuous event times to enable more realistic temporal modeling.
    By leveraging a self-exciting Hawkes process~\cite{hawkes1971spectra} and Ogata's thinning algorithm~\cite{ogata1981lewis}, SRP generates irregular, bursty event arrivals while enforcing temporal consistency across foreign-key links.
    Furthermore, temporal feature fluctuations are modeled via a continuous-time Ornstein--Uhlenbeck process~\cite{uhlenbeck1930theory}, ensuring that feature dependence naturally decays as the time gap between events increases.
    
    \item \textbf{Conditional and Informative Missingness:} Rather than injecting missing values uniformly at random, SRP generates heterogeneous, structured missingness patterns.
    Our framework samples column-specific sparsity levels and dynamically assigns mixed missingness mechanisms to better reflect real-world data collection and logging processes.
\end{itemize}

\section{Background and Methodology}
Our methodology builds upon PLUREL~\cite{kothapalli2026plurel}, a foundational three-stage architecture for synthesizing relational databases from scratch.
While we retain its overarching schema-generation and causal framework (Section~\ref{sec:plurel}), PLUREL's reliance on uniform block-level connectivity, unstructured missingness, and evenly spaced temporal grids fails to capture the distributional complexity of real-world data.
\model addresses these limitations by introducing three expressive mechanisms.
First, Section~\ref{sec:dchsbm} introduces a \emph{Degree-Corrected Hierarchical Stochastic Block Model} that augments hierarchical connectivity with node-specific popularity parameters to reproduce heavy-tailed enterprise reference patterns.
Second, Section~\ref{sec:time} develops \emph{Irregular Continuous-Time Modeling}, which decouples discrete row indices from continuous event times using Hawkes processes to capture realistic transaction bursts and self-exciting dynamics.
Finally, Section~\ref{sec:missing} presents \emph{Conditional Missing-Value Generation}, replacing uniform random masking with dynamic, column-specific sparsity models that reflect actual data-collection processes.

\subsection{The PLUREL Framework}\label{sec:plurel}
PLUREL~\cite{kothapalli2026plurel} synthesizes a relational database from scratch in three stages.
First, it generates a schema as a directed acyclic graph $\mathcal{G}$ from a family of random directed acyclic graphs (DAGs) $\mathcal{P}_{\mathcal{G}}$, where nodes are tables and edges encode primary–foreign key connectivity.
A topological ordering of $\mathcal{G}$ fixes the generation order: first-level tables are synthesized independently, and later tables conditionally on their parents' feature columns.
Nodes with out-degree $\geq 1$ are entity tables and the rest activity tables; each table $T$ is assigned a row count $R_T$ and a feature-column count sampled from predefined distributions.

Second, PLUREL populates each foreign-key column of a child table $T$ by sampling primary keys from a parent $\tilde{T}\in Pr(T,G)$.
To reproduce the hierarchical connectivity of real databases, rows of $T$ and $\tilde{T}$ are partitioned into corresponding block hierarchies and linked via a Hierarchical Stochastic Block Model (HSBM) with level-wise probabilities $\mathbf{P}[l]$, where the level-$l$ block assignments $b_i^l$ and $\tilde{b}_j^l$ set the reference probability that child row $i\in T$ selects parent row $j\in\tilde{T}$:
\begin{equation}
\mathbb{P}(j\to i)=\frac{s_{ij}}{\sum_{k=1}^{M} s_{ik}},
\qquad
s_{ij}=\prod_{l=1}^{L}\mathbf{P}[l]\big[\tilde{b}^{l}_{j},b^{l}_{i}\big].
\label{eq:hsbm}
\end{equation}
Here $L$ is the number of hierarchy levels, $s_{ij}$ the unnormalized affinity between rows $i$ and $j$, and $M=\lvert\tilde{T}\rvert$ the number of candidate parent rows, so each child row selects a single parent with probability proportional to its cumulative block affinity.

Third, PLUREL generates cell values using a per-table Structural Causal Model whose causal graph $C_T$ is sampled from a prior.
Tables are produced in schema topological order so that every parent is available before its children, and within each table the feature nodes of $C_T$ are evaluated in their own topological order.
Each node $v_i$ is computed by a structural mechanism $H_i$ that combines its predecessors in $C_T$, the feature values projected from parent tables through foreign keys, and an exogenous input $u_i$:
\begin{equation}
z_i = H_i\!\left(
\bigcup_{\tilde{T}\in Pr(T,G)} \mathcal{V}^{F}_{\tilde{T}},
\, Pr(v_i,C_T),
\, u_i
\right).
\end{equation}
where $Pr(T,G)$ and $Pr(v_i,C_T)$ denote the parent tables of $T$ and the predecessors of $v_i$, $\mathcal{V}^{F}_{\tilde{T}}$ the parent features projected via foreign keys, and $u_i$ the exogenous input to $v_i$: an external noise term that drives $v_i$ independently of the other variables in the causal graph. Nodes of $C_T$ with no predecessors are \emph{source nodes}, whose values are determined by their exogenous input alone.
Evaluating all nodes yields one row of $T$.
Temporal dependence is introduced by setting each source node's exogenous input at row $r$ to the average of a trend, a cyclical, and a stochastic component, $u_i(r)=\operatorname{avg}\!\big(\operatorname{trend}(r),\operatorname{cycle}(r),\operatorname{fluc}(r)\big)$. The bounded power-law trend $\operatorname{trend}(r)=\min\!\big(s\,(r/R)^{\alpha}+o,\,b\big)$ yields constant, sub-linear, or super-linear drift; the sinusoidal cycle $\operatorname{cycle}(r)=\min\!\big(\max(s\,\sin(\pi r/p),\,l),\,b\big)$ captures periodic effects such as daily or seasonal variation; and the fluctuation $\operatorname{fluc}(r)=\min\!\big(\max(\lambda_n\,n,\,l),\,b\big)$ with $n\sim\mathcal{N}(0,1)$ adds bounded i.i.d.\ Gaussian noise. Here $R$ is the table's row count and the remaining parameters are drawn per source node: the scale $s$, power-law exponent $\alpha$, and offset $o$ shape the trend; the period $p$ sets the cycle; the scale $\lambda_n$ sets the noise magnitude; and $l,b$ clip each component to a bounded range.
Finally, missing values are injected by replacing randomly selected cells with \texttt{NULL}, i.e., completely at random.

\subsection{Degree-Corrected HSBM}\label{sec:dchsbm}
PLUREL's foreign key generation relies on an HSBM, which imposes uniform edge probabilities among rows assigned to the same block.
However, this mechanism fails to capture the scale-free degree distributions inherent to real-world databases.
In practice, a tiny number of primary key rows act as extreme structural super-nodes (such as market-dominating products like iPhones or mega-merchants like Amazon) that attract millions of downstream foreign-key references~\cite{karrer2011stochastic,ball2011efficient}.
The lack of degree skewness and hub nodes in synthetic schemas generated by PluRel creates a structural gap between synthetic pretraining data and real enterprise distributions

To solve this problem, we introduce Degree-Corrected HSBM (DC-HSBM), which incorporates node-specific popularity parameters into the hierarchical foreign key sampling process. 
Specifically, to inject degree heterogeneity while preserving cluster locality, DC-HSBM assigns an intrinsic popularity parameter $\theta_j > 0$ to each parent node $j$.
Formally, we modify the unnormalized affinity score $s_{ij}$ between parent row $j$ and child row $i$ from Equation~\ref{eq:hsbm} as follows:
\begin{equation}
s_{ij} = \theta_j \cdot \prod_{l=1}^L \mathbf{P}[l][\tilde{b}_j^l, b_i^l].
\label{eq:dchsbm}
\end{equation}
To simulate realistic power-law connectivity, the popularity parameter $\theta_j$ is sampled from a heavy-tailed distribution, such as a log-normal distribution or a Pareto distribution.
By scaling the block-matching probability by $\theta_j$, DC-HSBM successfully decouples high-level community structure from individual node degree.
As a result, entities with exceptionally large $\theta_j$ values naturally emerge as structural super-nodes that receive massive volumes of foreign key references, mirroring real-world relational dynamics driven by market-dominating products or high-volume merchants.

\subsection{Irregular Continuous-Time Modeling}\label{sec:time}

Real-world events rarely occur on a fixed temporal grid.
Instead, actions like purchases, transactions, or user interactions happen at irregular intervals and often arrive in bursts, where one event triggers others.
The standard PLUREL model, however, uses evenly spaced row positions to represent time.
This assigns uniform temporal gaps to neighboring rows, failing to capture realistic dynamics like long dormant periods and sudden spikes in activity.
To address this issue, we decouple the discrete row index from continuous event time.
Rather than treating row indices as timestamps, we first generate an irregular sequence of event times $t_1 < t_2 < \dots < t_R$, and then assign the $r$-th timestamp $t_r$ to the $r$-th row.
This ensures temporal features depend on actual elapsed time, rather than just sequence order.

\textbf{Hawkes-driven event arrivals.}
To model mutually dependent, clustered events, we use a self-exciting Hawkes process \cite{hawkes1971spectra}.
This captures both baseline background activity and event-driven excitation.
The conditional intensity---representing the instantaneous event-arrival rate at time $t$---is defined as:
\begin{equation}
\lambda(t) = \mu(t) + \sum_{t_i<t} \alpha \exp\left[-\beta(t-t_i)\right] \label{eq:hawkes}
\end{equation}
Here, $\mu(t)>0$ is the baseline rate, which can be constant or periodic to reflect daily or seasonal patterns.
The summation is the self-exciting term: each past event $t_i$ temporarily spikes the probability of future events by $\alpha$, which then decays exponentially at rate $\beta$.
This naturally yields realistic inactive intervals punctuated by dense event bursts.

\textbf{Sampling event times with Ogata's thinning.}
Because the intensity $\lambda(t)$ updates dynamically after every event, we cannot sample inter-arrival times from a simple exponential distribution.
Instead, we use Ogata's thinning algorithm \cite{ogata1981lewis} to perform rejection sampling under a local upper bound.
From a current time $t$, we define a local upper bound $\bar{\lambda} \geq \lambda(s)$ for the candidate interval.
We sample a candidate gap $\Delta t \sim \operatorname{Exponential}(\bar{\lambda})$ to propose the next event time $t' = t + \Delta t$.
This candidate is accepted with probability $\frac{\lambda(t')}{\bar{\lambda}}$ (i.e., if a uniform draw $u \sim \operatorname{Uniform}(0,1)$ is $\leq \frac{\lambda(t')}{\bar{\lambda}}$).
Otherwise, it is rejected and the procedure repeats.
This accurately reproduces the time-varying density of the Hawkes process.

\textbf{Mapping continuous time to relational rows.}
After sampling, the accepted timestamps ($t_1 < t_2 < \dots < t_R$) are mapped sequentially to table rows.
The row index $r$ becomes just an identifier, while $t_r$ dictates the timing.
To maintain valid foreign-key relationships across temporal tables, we enforce strict chronological consistency: a child row can only reference a parent row if $t_{\mathrm{parent}} \leq t_{\mathrm{child}}$.
This allows simultaneous events but prevents causality violations where a child references a future parent event.

\textbf{Continuous-time feature evolution.}
With timestamps decoupled from row indices, we must update how exogenous temporal features are evaluated.
As in Section \ref{sec:plurel}, the input for each source node remains an average of three components---trend, cycle, and fluctuation---but they are now evaluated at the continuous time $t_r$:
\begin{equation}
u_i(t_r) = \operatorname{avg}\left( \operatorname{trend}(t_r),\; \operatorname{cycle}(t_r),\; \operatorname{fluc}(t_r) \right) \label{eq:exog}
\end{equation}
The \textbf{trend} and \textbf{cycle} components remain deterministic functions (bounded power-law and sinusoidal, respectively).
Evaluating them at $t_r$ simply allows them to correctly track long-term growth and seasonal effects over actual elapsed time rather than row counts.
The \textbf{fluctuation} component, however, requires a structural change.
PLUREL originally used independent row-wise Gaussian noise, ignoring the fact that closely spaced events should have highly correlated fluctuations.
We replace this i.i.d.\ noise with a continuous-time Ornstein--Uhlenbeck (OU) process $X_{t_r}$.
For a time gap $\Delta t_r = t_r - t_{r-1}$, the fluctuation $\operatorname{fluc}(t_r)=X_{t_r}$ evolves as:
\begin{equation}
X_{t_r} = \mu_X + \left(X_{t_{r-1}}-\mu_X\right)e^{-\theta\Delta t_r} + \sigma \sqrt{ \frac{1-e^{-2\theta\Delta t_r}}{2\theta} } \;\epsilon_r, \qquad \epsilon_r\sim\mathcal{N}(0,1) \label{eq:ou}
\end{equation}
where $\mu_X$ is the mean, $\theta$ is the mean-reversion rate, and $\sigma$ is the stochastic variation.
This ensures that rapid successions of events share similar noise, while events separated by long gaps become nearly independent.
In the large-gap limit ($\theta\Delta t_r \to \infty$), the OU process collapses back into an i.i.d.\ Gaussian draw, recovering PLUREL's original row-wise noise as a special case.

\subsection{Conditional Missing-Value Generation}\label{sec:missing}

In real-world relational databases, missing values frequently convey structural information rather than occurring arbitrarily, reflecting intrinsic patterns in data collection, recording, and generation processes.
Although the majority of attributes typically maintain high completeness, a subset may exhibit severe sparsity, where the probability of missingness is governed by either corollary attributes or antecedent values within the column itself.
However, previous SOTA workflows (such as PLUREL) instantiate missingness by injecting \texttt{NULL} values independently into uniformly selected cells, which corresponds to an oversimplified missing-completely-at-random (MCAR) paradigm.
To simulate more realistic database incompleteness, we propose a conditional, column-specific masking framework designed to jointly model heterogeneous sparsity profiles and diverse missingness mechanisms.

Following the standard missing-data taxonomy~\citep{rubin1976inference,little2019statistical}, we assign each column to one of three mechanisms based on its underlying dependencies: \emph{random} (missing completely at random, MCAR), \emph{covariate-conditioned} (missing at random, MAR), or \emph{self-conditioned} (missing not at random, MNAR).
While the assigned mechanism dictates the structural pattern of missingness, the overall magnitude of sparsity for a given column $c$ is first determined by sampling a per-column-missingness rate
\begin{equation}
\rho_c \sim \operatorname{Beta}(\alpha_{\rho}, \beta_{\rho}),
\label{eq:beta}
\end{equation}
where a right-skewed parameterization ensures that only a marginal subset of columns manifests substantial sparsity.
For a table comprising $N$ records, the absolute number of masked entries is deterministically computed as $n_c = \lfloor \rho_c N \rfloor$.
Under MCAR mechainism, the masking process is strictly independent of any observed data.
Consequently, we uniformly sample $n_c$ row indices without replacement and apply the mask to the corresponding cells.
Under MAR, the missingness in a target column $c$ is causally dependent upon an observed conditioning column $d \neq c$.
We sort the records based on their values in column $d$, uniformly select either the lower or upper tail of this distribution, and mask the top $n_c$ rows within the chosen partition.
Under MNAR, the probability of missingness is directly predicated upon the underlying, unobserved value of the target column itself.
We similarly sort the records by their values in column $c$, randomly isolate either the lower or upper tail, and subsequently mask the extreme $n_c$ rows.
Finally, cells selected by the corresponding masking mechanism are replaced by \texttt{NULL}.

To govern the distribution of these mechanisms and promote structural diversity across generated datasets, we sample database-level mixture weights
\begin{equation}
\boldsymbol{\pi} = \left( \pi_{\mathrm{MCAR}}, \pi_{\mathrm{MAR}}, \pi_{\mathrm{MNAR}} \right) \sim \operatorname{Dirichlet}(\boldsymbol{\alpha}).
\label{eq:dirichlet}
\end{equation}
Subsequently, the specific mechanism for each column is drawn as $m_c \sim \operatorname{Categorical}(\boldsymbol{\pi})$.
This framework enables each synthetic database to encapsulate a unique composite of missingness mechanisms, circumventing the limitations of a monolithic global masking probability.
Together, the column-specific sparsity distribution and the mixture of MCAR, MAR, and MNAR mechanisms produce heterogeneous and informative missingness patterns.
This design moves beyond treating missing values as unstructured random noise and better reflects the diverse data-collection, logging, and selection processes observed in real-world relational databases.
\section{Experiment Setup}
In this section we describe the setup for the experiments that were carried out to evaluate the fidelity and usefulness of the data generated using SRP for relational transformer pretraining. Section~\ref{sec:datasetsetup} describes the dataset generation setup that is shared by the experiments. Experiment specific setup has been laid out in Sections~\ref{sec:discsetup} and ~\ref{sec:rtsetup}.

\subsection{Datasets Setup}\label{sec:datasetsetup}
We use 6 datasets from RelBench~\cite{relbench}: rel-amazon, rel-avito, rel-f1, rel-hm, rel-stack, and rel-trial for real world datasets.
Each dataset contains relational database and the forecasting task tables.
We use \model and PLUREL to generate synthetic datasets.
The generation of a single relational database is dependent on a seed parameter.
To encourage diversity, every synthetic database is generated by independently sampling hyperparameters rather than fixing a single configuration.
In total, we generate 1,500 synthetic databases, of which 1,024 are used for synthetic pretraining. 
Foreign-key popularity parameters for the augmented HSBM described in Section~\ref{sec:dchsbm}, Beta and Dirichlet parameters for missing value generation described in Section~\ref{sec:missing} as well as Hawkes self-excitation parameter and Ornstein--Uhlenbeck mean-reversion rate used for temporal modeling in Section~\ref{sec:time} are designed to balance realism and diversity while avoiding unrealistic synthetic data distributions. Details and rationale behind implementation can be found in the Section~\ref{appendix}.

\subsection{Discriminator Evaluation Setup}\label{sec:discsetup}
We train a lightweight Graph Neural Network (GNN) discriminator to distinguish real from synthetic samples to test the realism of the generated data.
The GNN consists of three message-passing graph convolution layers with 128 hidden dimensions, followed by masked mean and max pooling and a two-layer MLP classifier.
Node features are first projected from 11 dimensions to the hidden space.
ReLU activations and LayerNorm are applied throughout.

\textbf{Subgraph Sampling and Feature Design}
We apply strict temporal filtering, retaining only nodes whose timestamps precede that of the source node for creating subgraphs from Relbench and synthetic data.
A random seed node collects 1-hop and 2-hop past neighbors and exactly 299 nodes are randomly sampled to form a consistent 300-node subgraph structure. 
Each node in the subgraph is described by 9 features that jointly capture topological structure and temporal pattern:
(1) normalized column width (the number of columns divided by the maximum column count);
(2) node degree of the entire graph;
(3) node degree of the corresponding subgraph;
(4) hop distance from the seed node;
(5)(6)(7) the mean, standard deviation, and tail percentage of the NaN values;
(8) the relative time difference between the source and target nodes; and
(9) whether the node carries a time label.

We train the discriminator using AdamW (learning rate $1\times10^{-3}$, weight decay $1\times10^{-4}$) with batch size 64 for 25 epochs.
A cosine annealing learning-rate scheduler and early stopping (patience 2) are adopted.
Binary cross-entropy is used for real/synthetic classification.

\subsection{Relational Transformer Pretraining Setup}\label{sec:rtsetup}

We set batch size as 128, context length of 1024, same as PLUREL.
We use BFS with sampling width of 128 for graph sampling, optimization is performed with AdamW at weight decay 0.1 and a peak learning rate of $5 \times 10^{-4}$; the schedule warms up linearly over the first 20\% of steps and then decays linearly to zero across the remainder.
We utilize A100 and RTX 6000 to conduct the experiments.


\section{Results}
In this section we share results from our experiments which demonstrate that synthetic data generated using \model successfully replicates patterns found in real relational databases, and improves downstream performance in classification and regression tasks indicating its utility for scalable learning.

\subsection{SRP successfully replicates real-world heavy-tailed topological structures, bursty temporal patterns, and diverse missingness behaviors}
\begin{figure}[!ht]
    \centering

    \begin{subfigure}[t]{0.325\textwidth}
        \centering
        \includegraphics[width=\linewidth]{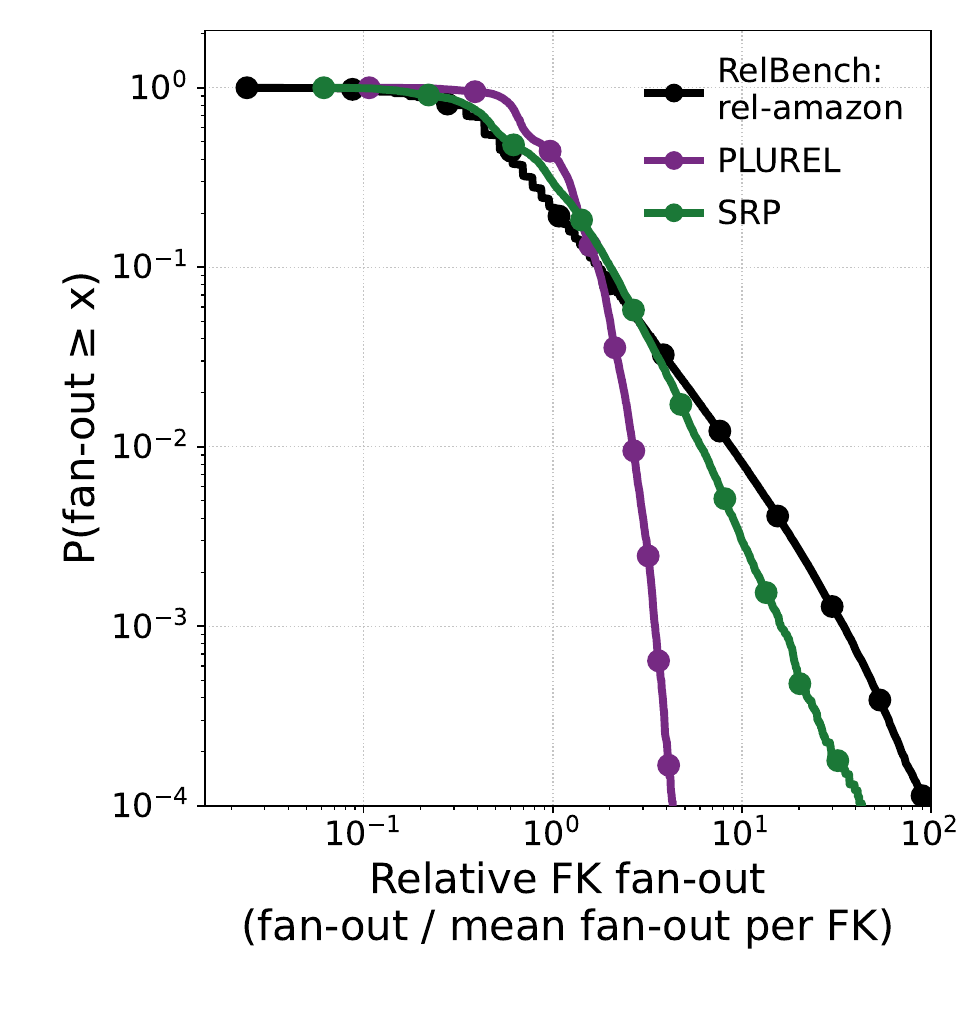}
        \caption{Foreign-key fan-out }
        \label{fk}
    \end{subfigure}
    \hfill
    \begin{subfigure}[t]{0.325\textwidth}
        \centering
        \includegraphics[width=\linewidth]{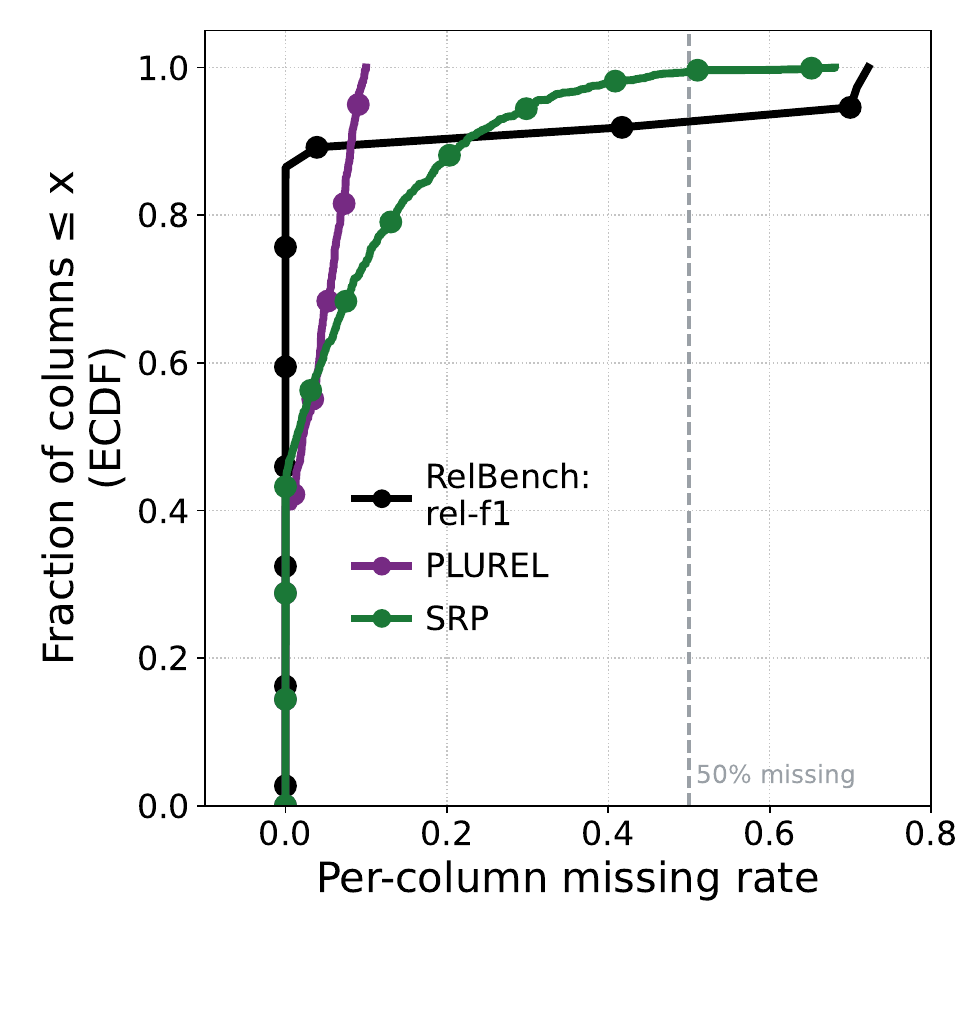}
        \caption{Missing-value distribution}
        \label{nan}
    \end{subfigure}
    \hfill
    \begin{subfigure}[t]{0.325\textwidth}
        \centering
        \includegraphics[width=\linewidth]{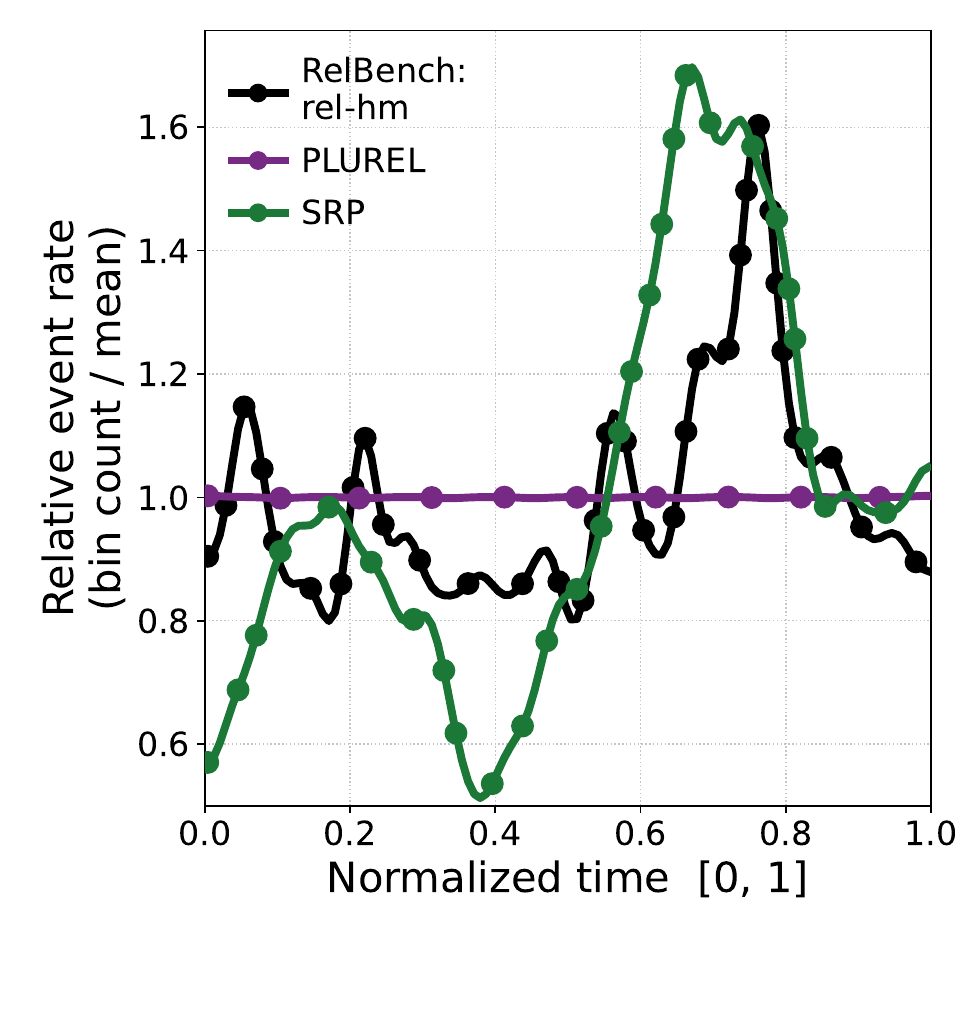}
        \caption{Temporal burstiness}
        \label{temporal}
    \end{subfigure}

     \caption{Qualitative comparison between real data, PLUREL and SRP using RelBench datasets with most contrast from PLUREL}

    \label{fig:qualitative}
\end{figure}

A qualitative comparison of RelBench datasets against PLUREL and SRP demonstrates that our three main contributions allow us to generate more realistic synthetic data that results in SRP closely matching RelBench distributions.
Figure~\ref{fk} illustrates the cumulative distribution function (CDF) of normalized foreign-key fan-out.
The x-axis is the normalized fan-out of each parent node, and the y-axis is the probability that the fan-out exceeds a given value.
Compared with PLUREL, our method produces a heavier-tailed distribution that more closely matches the real database, indicating more realistic heterogeneous node popularity and effectiveness of degree-corrected HSBM.
Figure~\ref{nan} shows the empirical cumulative distribution function (ECDF) of per-column missing rates.
The x-axis is the missing rate of each column, and the y-axis is the fraction of columns with missing rates below a given value.
Compared with PLUREL, the distribution produced by SRP closely matches the real database, exhibiting diverse missingness patterns.
Figure~\ref{temporal} indicates the relative event rate over normalized time.
The x-axis represents normalized time, and the y-axis denotes the event rate normalized by the average event rate.
PLUREL generates nearly uniform event arrivals, our method produces bursty temporal patterns that more closely resemble real data.

\FloatBarrier

\subsection{SRP reduces an adversarial discriminator’s detection AUROC by 4\% compared to the baseline}

High-quality synthetic databases must faithfully replicate not just single-table structures, but also complex relational networks. 
To rigorously evaluate distributional similarity across both node features and graph topology, we frame the validation as an adversarial machine learning task. This experiment tests and establishes the structural fidelity of the data generated by \model. We report test AUROC averaged over the folds. Here lower AUROC values indicate that synthetic databases are more difficult to distinguish from real ones and the superiority of the framework that was used to generate the data.

We evaluate on six real databases and twelve synthetic databases using a leave-one-real × leave-one-synthetic protocol, resulting in 72 evaluation folds.
In each fold, one real database and one synthetic database are held out for testing, while another real/synthetic pair is used for validation.
We sample 300 subgraphs from each database and report AUROC and accuracy averaged over three random seeds.

Note that lower values are better here, i.e., an AUROC closer to 50\% indicates that the discriminator cannot separate the two sources, i.e. that the synthetic databases are structurally indistinguishable from real ones, whereas values approaching 100\% indicate that the generative process leaves detectable signatures.
 \begin{table}[!ht]
    \centering
    \caption{Discriminator AUROC: PLUREL vs SRP (Lower is better)}
    \label{tab:disc}
    \begin{tabular}{l rr}
    \toprule
    & \multicolumn{2}{c}{AUROC (\%) $\downarrow$} \\
    \cmidrule(lr){2-3}
    Dataset & PLUREL & SRP \\
    \midrule
    \texttt{rel-amazon} & 99.8 & \textbf{97.8} \\
    \texttt{rel-avito} & \textbf{94.1} & 99.0 \\
    \texttt{rel-f1} & 99.8 & \textbf{90.6} \\
    \texttt{rel-hm} & 100.0 & \textbf{99.9} \\
    \texttt{rel-stack} & 100.0 & \textbf{84.1} \\
    \texttt{rel-trial} & 100.0 & \textbf{98.4} \\
    \cmidrule(lr){1-3}
    Overall & 98.9 & \textbf{95.0} \\
    \bottomrule
    \end{tabular}
  \end{table}

Table~\ref{tab:disc} shows overall SRP achieves a lower AUROC and lower accuracy than PLUREL, indicating that the SRP generated databases are more difficult to distinguish from real ones.
Performance improves on five of the six datasets, with particularly large gains on \texttt{rel-stack} and \texttt{rel-f1}.
The consistent improvements on most datasets and the overall reduction in discrimination performance demonstrate that our proposed heterogeneous foreign-key connectivity, temporal, and missing-value modeling significantly improve the realism of the generated relational databases.
\FloatBarrier

\subsection{SRP consistently improves downstream zero-shot classification and regression performance, when synthetic data is used for RT Pretraining}
This section contains the details of the experiments that were conducted to validate if relational transformers trained on the data generated by \model see performance gains in downstream tasks.
Following PLUREL~\cite{kothapalli2026plurel}, we adopt the 12-layer RT architecture with two modifications.
First, the 'full' attention mask is omitted, as its benefit is limited and dropping it lowers compute cost.
Second, Query–Key Normalization is applied to the relational attention layers to stabilize training and prevent early overfitting.
Zero-shot performance on RelBench and Phone Affinity dataset is measured using AUROC over the 17 binary classification tasks and $R^2$ over the 11 regression tasks.

Table~\ref{tab:rt} shows that our synthetic databases consistently improve RT pretraining performance in both the \emph{Synthetic + Real} and \emph{Synthetic only} settings.
Compared with PLUREL, our method achieves higher average AUROC on the classification tasks (+0.6\% in Synthetic + Real, and +1.6\% in Synthetic only) and higher average $R^2$ on the regression tasks (+2.1\% in Synthetic + Real, and +19.4\% in Synthetic only).
The gains are especially clear in the Synthetic only setting, which isolates the quality of the generated databases themselves.
In particular, we obtain notable improvements on tasks such as \texttt{rel-stack} \texttt{user-engagement}, \texttt{rel-f1} \texttt{driver-top3}, and \texttt{rel-amazon} \texttt{user-ltv}, suggesting that the generated relational structures and temporal patterns are more useful for pretraining than those produced by PLUREL. 
\begin{table*}[!ht]
  \centering
  \caption{RT downstream results. Test AUROC (classification) / R$^2$ (regression), mean over 4 seeds;
  (Higher is better) \textbf{Bold} = best per group.\\
  {\footnotesize $^{\ddagger}$This task is unlearnable for both PLUREL and SRP (using only the synthetic data) so we decided to use zero to represent percentage change}}
  \label{tab:rt}
  \resizebox{\textwidth}{!}{%
  \begin{tabular}{ll r rrr rrr}
  \toprule
  & & & \multicolumn{3}{c}{Synthetic + Real} & \multicolumn{3}{c}{Synthetic only} \\
  \cmidrule(lr){4-6}\cmidrule(lr){7-9}
  Dataset & Task & Real only & PLUREL & SRP & $\Delta\%$ & PLUREL & SRP & $\Delta\%$ \\
  \midrule
  \multicolumn{9}{l}{\textit{AUROC (\%) for classification. Higher is better. Majority baseline 50.0.}}
  \\
  \midrule
  \texttt{rel-amazon} & \texttt{item-churn} & 72.8 & 72.8 & \textbf{72.9} & \cellcolor{green!20}+0.1 & 72.0 & \textbf{72.8} & \cellcolor{green!20}+1.1 \\
  \texttt{rel-amazon} & \texttt{user-churn} & \textbf{65.2} & 65.0 & 65.1 & \cellcolor{green!20}+0.2 & 64.8 & \textbf{65.1} & \cellcolor{green!20}+0.5 \\
  \texttt{rel-avito} & \texttt{user-clicks} & \textbf{51.0} & 43.6 & 43.6 & +0.0 & 43.2 & \textbf{43.6} & \cellcolor{green!20}+0.9 \\
  \texttt{rel-avito} & \texttt{user-visits} & 59.1 & 63.4 & \textbf{63.7} & \cellcolor{green!20}+0.5 & 63.6 & \textbf{63.7} & \cellcolor{green!20}+0.2 \\
  \texttt{rel-f1} & \texttt{driver-dnf} & 78.7 & 81.5 & \textbf{81.9} & \cellcolor{green!20}+0.5 & 76.7 & \textbf{76.7} & +0.0 \\
  \texttt{rel-f1} & \texttt{driver-top3} & 86.0 & 86.2 & \textbf{87.4} & \cellcolor{green!20}+1.4 & 82.5 & \textbf{82.9} & \cellcolor{green!20}+0.5 \\
  \texttt{rel-hm} & \texttt{user-churn} & \textbf{66.7} & 64.9 & 66.0 & \cellcolor{green!20}+1.7 & \textbf{61.5} & 60.8 & \cellcolor{red!20}-1.1 \\
  \texttt{rel-stack} & \texttt{user-badge} & 80.4 & 83.0 & \textbf{83.1} & \cellcolor{green!20}+0.1 & 81.6 & \textbf{82.4} & \cellcolor{green!20}+1.0 \\
  \texttt{rel-stack} & \texttt{user-engagement} & 77.5 & 86.8 & \textbf{88.0} & \cellcolor{green!20}+1.4 & 78.5 & \textbf{85.4} & \cellcolor{green!20}+8.8 \\
  \texttt{rel-trial} & \texttt{study-outcome} & 52.0 & 54.6 & \textbf{54.7} & \cellcolor{green!20}+0.2 & 50.7 & \textbf{52.9} & \cellcolor{green!20}+4.3 \\
  \cmidrule(lr){1-9}
  \multicolumn{2}{c}{Mean} & 68.9 & 70.2 & \textbf{70.6} & \cellcolor{green!20}+0.6 & 67.5 & \textbf{68.6} & \cellcolor{green!20}+1.6 \\
  \midrule
  \multicolumn{9}{l}{\textit{R$^2$ (\%) for regression. Higher is better. Mean baseline 0.0.}} \\
  \midrule
  \texttt{rel-amazon} & \texttt{item-ltv} & 29.4 & \textbf{37.8} & 37.4 & \cellcolor{red!20}-1.1 & 18.8 & \textbf{25.6} & \cellcolor{green!20}+36.2 \\
  \texttt{rel-amazon} & \texttt{user-ltv} & 16.9 & 20.9 & \textbf{22.5} & \cellcolor{green!20}+7.7 & 13.1 & \textbf{18.0} & \cellcolor{green!20}+37.4 \\
  \texttt{rel-avito} & \texttt{ad-ctr} & 4.1 & \textbf{5.9} & 5.4 & \cellcolor{red!20}-8.5 & \textbf{5.6} & 4.4 & \cellcolor{red!20}-21.4 \\
  \texttt{rel-f1} & \texttt{driver-position} & 46.3 & 54.0 & \textbf{54.3} & \cellcolor{green!20}+0.6 & 27.5 & \textbf{36.7} & \cellcolor{green!20}+33.5 \\
  \texttt{rel-hm} & \texttt{item-sales} & 9.1 & 16.3 & \textbf{17.5} & \cellcolor{green!20}+7.4 & 1.5 & \textbf{4.0} & \cellcolor{green!20}+166.7 \\
  \texttt{rel-stack} & \texttt{post-votes} & 21.5 & 23.4 & \textbf{24.2} & \cellcolor{green!20}+3.4 & 13.9 & \textbf{15.0} & \cellcolor{green!20}+7.9 \\
  \texttt{rel-trial} & \texttt{site-success} & 33.4 & 34.3 & \textbf{35.0} & \cellcolor{green!20}+2.0 & 34.9 & \textbf{35.0} & \cellcolor{green!20}+0.3 \\
  \texttt{rel-trial} & \texttt{study-adverse} & 1.1 & 1.2 & \textbf{1.5} & \cellcolor{green!20}+25.0 & \textbf{-0.1} & -0.7 & +0.0$^{\ddagger}$ \\
  \cmidrule(lr){1-9}
  \multicolumn{2}{c}{Mean} & 20.2 & 24.2 & \textbf{24.7} & \cellcolor{green!20}+2.1 & 14.4 & \textbf{17.2} & \cellcolor{green!20}+19.4 \\
  \bottomrule
  \end{tabular}%
  }
  \end{table*}

Overall, the downstream results show that our contributions not only make synthetic databases harder to distinguish from real ones, but also makes them more effective as pretraining data for relational foundation models. These results are consistent with our key contributions: degree-corrected foreign-key connectivity better captures heterogeneous relational structure, informative missingness improves feature realism, and continuous-time temporal modeling better matches the dynamics of real databases.
\FloatBarrier

\section{Conclusion}

We introduced Synthetic Relational Priors (\model), a framework for synthesizing relational databases entirely from scratch. Building on the three-stage generation paradigm of PLUREL, \model introduces three main contributions:
degree-corrected foreign-key connectivity that reproduces the heavy-tailed node popularity and structural super-nodes of real enterprise schemas, irregular continuous-time modeling that captures bursty, self-exciting event dynamics via a Hawkes process and Ornstein--Uhlenbeck feature evolution, and conditional
missing-value generation that yields heterogeneous, informative sparsity rather than uniform random masking. 

Our experiments validate each of these contributions. Qualitatively, \model closely matches RelBench along foreign-key fan-out, per-column missingness, and temporal
burstiness. Quantitatively, an adversarial GNN discriminator finds \model databases substantially harder to separate from real ones, lowering overall detection AUROC by 3.9 percentage points relative to PLUREL. Most importantly, this improved realism translates into downstream utility: when used to pretrain Relational Transformers, \model consistently raises zero-shot performance across classification and regression tasks, with the largest gains in the \emph{Synthetic only} setting (+1.6\% average AUROC and +19.4\% average $R^2$), which
demonstrates the superior quality of the generated data.

Together, these results show that our contributions made synthetic relational databases both
harder to distinguish from real ones and more effective as pretraining data, while preserving the diversity required for scalable Relational Foundation Model pretraining.

\newpage

\bibliographystyle{abbrvnat}
\bibliography{paper_context/5_ref}

@article{kothapalli2026plurel,
  title={PluRel: synthetic data unlocks scaling laws for relational foundation models},
  author={Kothapalli, Vignesh and Ranjan, Rishabh and Hudovernik, Valter and Dwivedi, Vijay Prakash and Hoffart, Johannes and Guestrin, Carlos and Leskovec, Jure},
  journal={arXiv preprint arXiv:2602.04029},
  year={2026}
}

@article{fey2025kumorfm,
  title={KumoRFM-2: Scaling Foundation Models for Relational Learning},
  author={Fey, Matthias and Kocijan, Vid and Lopez, Federico and Lenssen, J and Leskovec, Jure},
  journal={Technical whitepaper, Kumo AI},
  year={2026}
}

@book{harrington2016relational,
  title={Relational database design and implementation},
  author={Harrington, Jan L},
  year={2016},
  publisher={Morgan Kaufmann}
}

@book{kovalerchuk2000data,
  title={Data mining in finance: advances in relational and hybrid methods},
  author={Kovalerchuk, Boris and Vityaev, Evgenii},
  year={2000},
  publisher={Springer}
}

@inproceedings{dwivedi2025relational,
  title={Relational deep learning: Challenges, foundations and next-generation architectures},
  author={Dwivedi, Vijay Prakash and Kanatsoulis, Charilaos and Huang, Shenyang and Leskovec, Jure},
  booktitle={Proceedings of the 31st ACM SIGKDD Conference on Knowledge Discovery and Data Mining V. 2},
  pages={5999--6009},
  year={2025}
}

@inproceedings{ranjan2026relational,
  title={Relational transformer: Toward zero-shot foundation models for relational data},
  author={Ranjan, Rishabh and Hudovernik, Valter and Znidar, Mark and Kanatsoulis, Charilaos and Upendra, Roshan and Mohammadi, Mahmoud and Meyer, Joe and Palczewski, Tom and Guestrin, Carlos and Leskovec, Jure},
  booktitle={International Conference on Learning Representations},
  volume={2026},
  pages={69149--69174},
  year={2026}
}

@article{setyawati2020relational,
  title={Relational Database Management System (RDBMS)},
  author={Setyawati, Endang and Wijoyo, Hadion and Soeharmoko, Nyoto and others},
  year={2020},
  publisher={OSF}
}

@incollection{dove2015privacy,
  title={Privacy law, data sharing policies, and medical data: a comparative perspective},
  author={Dove, Edward S and Phillips, Mark},
  booktitle={Medical data privacy handbook},
  pages={639--678},
  year={2015},
  publisher={Springer}
}

@article{hoofnagle2019european,
  title={The European Union general data protection regulation: what it is and what it means},
  author={Hoofnagle, Chris Jay and Van Der Sloot, Bart and Borgesius, Frederik Zuiderveen},
  journal={Information \& communications technology law},
  volume={28},
  number={1},
  pages={65--98},
  year={2019},
  publisher={Taylor \& Francis}
}

@inproceedings{patki2016synthetic,
  title={The synthetic data vault},
  author={Patki, Neha and Wedge, Roy and Veeramachaneni, Kalyan},
  booktitle={2016 IEEE international conference on data science and advanced analytics (DSAA)},
  pages={399--410},
  year={2016},
  organization={IEEE}
}

@inproceedings{gueye2023row,
  title={Row conditional-TGAN for generating synthetic relational databases},
  author={Gueye, Mohamed and Attabi, Yazid and Dumas, Maxime},
  booktitle={ICASSP 2023-2023 IEEE International Conference on Acoustics, Speech and Signal Processing (ICASSP)},
  pages={1--5},
  year={2023},
  organization={IEEE}
}

@article{pang2024clavaddpm,
  title={Clavaddpm: Multi-relational data synthesis with cluster-guided diffusion models},
  author={Pang, Wei and Shafieinejad, Masoumeh and Liu, Lucy and Hazlewood, Stephanie and He, Xi},
  journal={Advances in Neural Information Processing Systems},
  volume={37},
  pages={83521--83547},
  year={2024}
}

@article{hollmann2022tabpfn,
  title={Tabpfn: A transformer that solves small tabular classification problems in a second},
  author={Hollmann, Noah and M{\"u}ller, Samuel and Eggensperger, Katharina and Hutter, Frank},
  journal={arXiv preprint arXiv:2207.01848},
  year={2022}
}

@article{hollmann2025accurate,
  title={Accurate predictions on small data with a tabular foundation model},
  author={Hollmann, Noah and M{\"u}ller, Samuel and Purucker, Lennart and Krishnakumar, Arjun and K{\"o}rfer, Max and Hoo, Shi Bin and Schirrmeister, Robin Tibor and Hutter, Frank},
  journal={Nature},
  volume={637},
  number={8045},
  pages={319--326},
  year={2025},
  publisher={Nature Publishing Group UK London}
}

@article{hawkes1971spectra,
  title={Spectra of some self-exciting and mutually exciting point processes},
  author={Hawkes, Alan G},
  journal={Biometrika},
  volume={58},
  number={1},
  pages={83--90},
  year={1971},
  publisher={Oxford University Press}
}

@article{ogata1981lewis,
  title={On Lewis' simulation method for point processes},
  author={Ogata, Yosihiko},
  journal={IEEE transactions on information theory},
  volume={27},
  number={1},
  pages={23--31},
  year={1981},
  publisher={IEEE}
}

@article{uhlenbeck1930theory,
  title={On the theory of the Brownian motion},
  author={Uhlenbeck, George E and Ornstein, Leonard S},
  journal={Physical review},
  volume={36},
  number={5},
  pages={823},
  year={1930},
  publisher={APS}
}

@article{karrer2011stochastic,
  title={Stochastic blockmodels and community structure in networks},
  author={Karrer, Brian and Newman, Mark EJ},
  journal={Physical Review E—Statistical, Nonlinear, and Soft Matter Physics},
  volume={83},
  number={1},
  pages={016107},
  year={2011},
  publisher={APS}
}

@misc{relbench,
      title={RelBench: A Benchmark for Deep Learning on Relational Databases},
      author={Joshua Robinson and Rishabh Ranjan and Weihua Hu and Kexin Huang and Jiaqi Han and Alejandro Dobles and Matthias Fey and Jan E. Lenssen and Yiwen Yuan and Zecheng Zhang and Xinwei He and Jure Leskovec},
      year={2024},
      eprint={2407.20060},
      archivePrefix={arXiv},
      primaryClass={cs.LG},
      url={https://arxiv.org/abs/2407.20060},
}

@article{ball2011efficient,
  title={Efficient and principled method for detecting communities in networks},
  author={Ball, Brian and Karrer, Brian and Newman, Mark EJ},
  journal={Physical Review E—Statistical, Nonlinear, and Soft Matter Physics},
  volume={84},
  number={3},
  pages={036103},
  year={2011},
  publisher={APS}
}

@inproceedings{hudovernik2024relational,
  title={Relational data generation with graph neural networks and latent diffusion models},
  author={Hudovernik, Valter},
  booktitle={NeurIPS 2024 Third Table Representation Learning Workshop},
  year={2024}
}

@article{barabasi2005origin,
  title={The origin of bursts and heavy tails in human dynamics},
  author={Barabasi, Albert-Laszlo},
  journal={Nature},
  volume={435},
  number={7039},
  pages={207--211},
  year={2005},
  publisher={Nature Publishing Group UK London}
}

@article{rubin1976inference,
  title={Inference and missing data},
  author={Rubin, Donald B},
  journal={Biometrika},
  volume={63},
  number={3},
  pages={581--592},
  year={1976},
  publisher={Oxford University Press}
}

@book{little2019statistical,
  title={Statistical Analysis with Missing Data},
  author={Little, Roderick J. A. and Rubin, Donald B.},
  edition={3rd},
  year={2019},
  publisher={John Wiley \& Sons},
  address={Hoboken, NJ}
}

\newpage

\section{Appendix}\label{appendix}

\subsection{Referenced Equations}
For convenience, we reproduce here the generation-process equations referenced in the setup rationale below, so that the relevant definitions are available without cross-referencing the main text.

The degree-corrected HSBM affinity score between parent row $j$ and child row $i$:
\begin{equation}
s_{ij} = \theta_j \cdot \prod_{l=1}^L \mathbf{P}[l][\tilde{b}_j^l, b_i^l].
\label{eq:dchsbm-app}
\end{equation}

The conditional intensity of the self-exciting Hawkes process governing event arrivals:
\begin{equation}
    \lambda(t)
=
\mu(t)
+
\sum_{t_i<t}
\alpha \exp\!\left[-\beta(t-t_i)\right]
\label{eq:hawkes-app}
\end{equation}

The exogenous input to each source node, evaluated at the generated event time $t_r$:
\begin{equation}
u_i(t_r)
=
\operatorname{avg}\!\left(
\operatorname{trend}(t_r),\;
\operatorname{cycle}(t_r),\;
\operatorname{fluc}(t_r)
\right).
\label{eq:exog-app}
\end{equation}

The Ornstein--Uhlenbeck fluctuation term for consecutive event times with gap $\Delta t_r=t_r-t_{r-1}$:
\begin{equation}
X_{t_r}
=
\mu_X
+
\left(X_{t_{r-1}}-\mu_X\right)e^{-\theta\Delta t_r}
+
\sigma
\sqrt{
\frac{1-e^{-2\theta\Delta t_r}}{2\theta}
}
\;\epsilon_r,
\qquad
\epsilon_r\sim\mathcal{N}(0,1).
\label{eq:ou-app}
\end{equation}

The column-specific missingness rate:
\begin{equation}
\rho_c \sim \operatorname{Beta}(\alpha_{\rho}, \beta_{\rho}),
\label{eq:beta-app}
\end{equation}
and the database-level mixture weights over the missingness mechanisms:
\begin{equation}
\boldsymbol{\pi} = \left( \pi_{\mathrm{MCAR}}, \pi_{\mathrm{MAR}}, \pi_{\mathrm{MNAR}} \right) \sim \operatorname{Dirichlet}(\boldsymbol{\alpha}).
\label{eq:dirichlet-app}
\end{equation}

\subsection{Datasets Setup Rationale}

Foreign-key popularity (the node parameter $\theta_j$ in Equation~\ref{eq:dchsbm-app}) is sampled from either a LogNormal or Pareto distribution with $\sigma\in[0.8,1.5]$ and $\alpha\in[1.5,3.0]$.
We restrict the Pareto exponent to moderate heavy-tailed regimes, preserving heterogeneous node popularity without allowing a few dominant hub nodes to overwhelm the graph for foreign-key generation.

Missing values are generated by first sampling a column-wise missing rate from a Beta distribution (the rate $\rho_c$ in Equation~\ref{eq:beta-app}) with $a\in[0.3,2]$ and $b\in[3,15]$, followed by a database-specific mixture of MCAR, MAR, and MNAR mechanisms with Dirichlet prior $(1,2,2)$ (the mixture weights $\boldsymbol{\pi}$ in Equation~\ref{eq:dirichlet-app}).
We retain the default Beta and Dirichlet hyperparameter ranges, as they already span the sparsity levels and missingness mechanisms observed across the real datasets.

To enhance temporal modeling, the Hawkes self-excitation parameter ($\alpha$ in Equation~\ref{eq:hawkes-app}) is sampled from $[0,0.3]$ for activity tables and $[0,0.1]$ for entity tables, while the Ornstein--Uhlenbeck mean-reversion rate ($\theta$ in Equation~\ref{eq:ou-app}) and seasonal frequency (the cyclical term in Equation~\ref{eq:exog-app}) are sampled from $[5,30]$ and $[0.5,10]$, respectively.
We further allow each table to contain between 3 and 60 feature columns and restrict root-column generators to temporal, Beta, and mixed distributions.
All remaining generation parameters follow the default implementation.
The Hawkes branching ratio (governed by $\alpha$ and $\beta$ in Equation~\ref{eq:hawkes-app}) is bounded well below the critical regime to generate bursty yet stable event streams, while the Ornstein--Uhlenbeck mean-reversion rate and seasonal frequency are constrained to exclude both nearly static and excessively noisy temporal dynamics.
Increase in the allowable table width better matches the diversity of real-world relational databases and restricts root-column generators to temporal, Beta, and mixed distributions, which more closely resemble realistic feature marginals.

\newpage

\end{document}